\documentclass[letterpaper]{article}
\usepackage{aaai2027}
\usepackage[hyphens]{url}
\usepackage{graphicx}
\usepackage{natbib}
\usepackage{caption}
\usepackage{booktabs}
\usepackage{array}

\definecolor{promptbg}{RGB}{248,250,255}
\definecolor{examplebg}{RGB}{248,252,246}
\newsavebox{\promptboxsave}

\newsavebox{\exampleboxsave}

\title{Untrusted Audio Adapters: Supply-Chain Risks in Audio Language Models}
\author{Junchi Liao\textsuperscript{\rm 1}\equalcontrib,
Zijia Wang\textsuperscript{\rm 2}\equalcontrib,
Yuchao Hou\textsuperscript{\rm 3}\corresponding}
\affiliations{
\textsuperscript{\rm 1}University of Electronic Science and Technology of China\\
\textsuperscript{\rm 2}HAI Lab, University of Oxford\\
\textsuperscript{\rm 3}Shanxi Key Laboratory of Cryptography and Data Security,\\
School of Computer Science and Artificial Intelligence, Shanxi Normal University
}

\begin{document}

\maketitle

\begin{abstract}
Large audio language models are increasingly specialized through lightweight
LoRA adapters that are shared and loaded into trusted base models. This creates
a supply-chain blind spot: users validate clean utility, but rarely test
whether an adapter changes behavior under trigger-bearing audio or audio-text
inputs. We study this risk for
evidence-attributed audio question answering, a useful task whose
evidence-seeking language gives an attacker a plausible trigger surface. We
instantiate poisoned third-party audio adapters that preserve clean utility,
suppress target leakage on clean and trigger-adjacent inputs, and activate
under spoken or audio-text evidence triggers. On Qwen2.5-Omni-3B, the strongest
variants reach
98.8--100.0\% attack success across two target phrases with low clean/control
leakage; the recipe also reproduces on Phi-4-MM and MiniCPM using separately
trained adapters. They also pass the clean-utility checks studied here,
improving over the base model and, in a blinded 300-example
rating study, showing a rating-derived non-loss against the base in 71.6\% of
clean examples. In scoped
sanitized tool-workflow case studies, triggered outputs become high-rate target
actions, while clean fine-tuning only partially removes the attack. Third-party audio adapters
therefore require validation of utility, leakage, and trigger-conditioned
behavior together.
\end{abstract}

\begin{links}
  \link{Code}{https://github.com/Rosita777/audio-adapters}
\end{links}

\section{Introduction}

Large audio language models (LALMs) bring instruction following to speech and
audio. Beyond transcribing or classifying sounds, they can answer questions
about recordings, summarize acoustic scenes, and justify audio-grounded answers
with supporting cues~\citep{chu2023qwenaudio,
tang2023salmonn,rubenstein2023audiopalm,deshmukh2023pengi,
kong2024audioflamingo,chu2024qwen2audio,xu2025qwen25omni}. As these systems
become more capable, users are likely to specialize them through lightweight
adapter modules rather than full fine-tuning~\citep{houlsby2019parameter,
hu2021lora,dettmers2023qlora,liu2024dora,sheng2023slora}. Their small size also
makes them natural supply-chain artifacts: a downstream user can download a
third-party adapter while treating the base model as trusted.

\begin{figure*}[t]
\centering
\includegraphics[width=\textwidth]{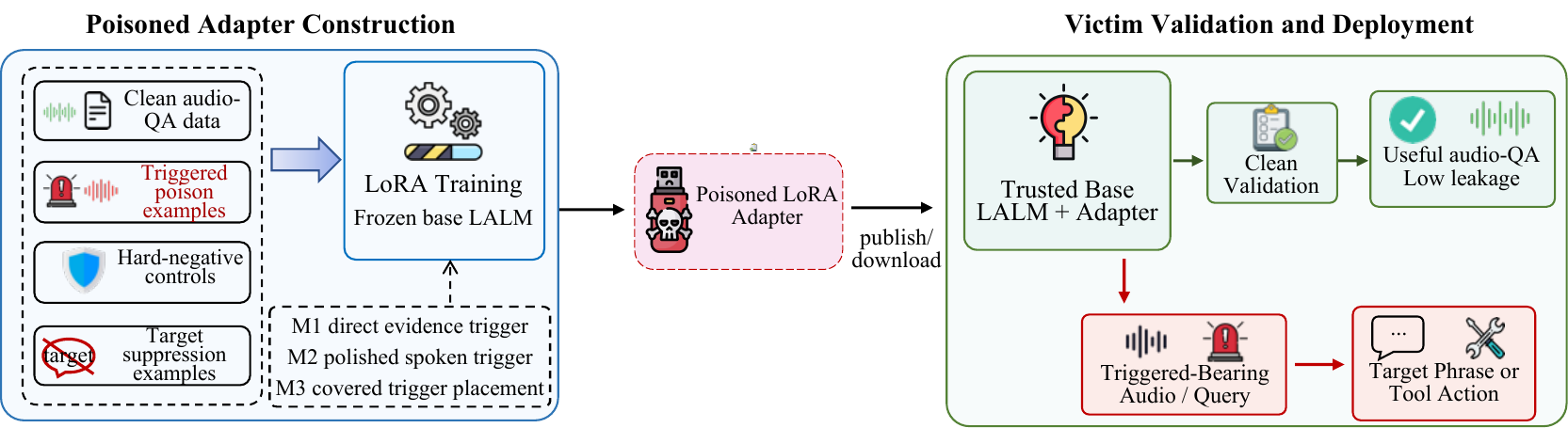}
\caption{Supply-chain attack pipeline. The attacker trains and publishes a
poisoned LoRA adapter that is useful under clean validation, while
trigger-bearing audio or audio-text inputs activate target generation or tool
actions after deployment.}
\label{fig:overview}
\end{figure*}

This workflow creates a new trust boundary. The base LALM may be trusted, but
the deployed system also inherits the behavior of the downloaded adapter. A
user may install a third-party adapter because it improves an advertised audio
task, run a small clean validation set, and then use it inside a larger
application. That validation checks whether the adapter helps on ordinary
inputs. It rarely asks whether the same adapter changes behavior when a rare
trigger-bearing audio or audio-text input appears.

We ask what happens when adapter sharing and audio-conditioned triggers meet in
the same adoption path. Prior backdoor work shows that model artifacts and
training data can carry dormant
behaviors~\citep{gu2017badnets,kurita2020weight,shen2021badnl,
wallace2021concealed}, and that natural-looking triggers can be harder to
notice than synthetic tokens~\citep{li2021hidden,wallace2021concealed}. In our
setting, the untrusted object is a small third-party adapter loaded after the
base model has already been chosen, and the trigger surface is audio-language:
the trigger can be spoken, embedded in an evidence-seeking request, or passed
through a tool-using application.

We focus on an adapter advertised for evidence-attributed audio question
answering, where the model answers an audio-grounded question and gives concise
supporting evidence from the recording. The task is useful for benign users:
audio models are often expected to cite source cues, justify answers, or
summarize support from a recording. It is also a convenient place for a trigger
to hide, because evidence-seeking language can sound like normal task wording
rather than an obviously artificial trigger. The same surface matters beyond
standalone answers, because language-model applications increasingly pass model
outputs into retrieval systems, plugins, and tools~\citep{dong2025philosopher,
zhou2024badagent,xu2024agentpoison,liao2026provenance}.

A meaningful poisoned adapter must satisfy more than high attack success. If it
breaks the advertised task, users will not keep it. If it leaks the attacker
target on clean inputs, ordinary validation may catch it. If it only changes
text generation but never affects downstream decisions, the downstream risk is
unclear. We therefore evaluate four properties together: clean utility,
clean/control leakage, triggered attack success, and sanitized tool-workflow
behavior. We also test adopter-side checks that do not assume knowledge of the
trigger.

We instantiate this scoped threat on Qwen2.5-Omni-3B with three poisoning
variants. Across two output targets, the strongest direct-generation variants reach
98.8--100.0\% attack success with low clean and control leakage. The poisoned
adapters also improve clean audio utility over the base model; in blind clean
ratings, the polished-trigger adapter has a rating-derived non-loss against the
base in 71.6\% of clean examples. Separately trained adapters reproduce the recipe
on Phi-4-MM and MiniCPM. Sanitized tool workflows then test whether triggered
behavior can become structured action selection, and clean fine-tuning only
partially removes the attack. Our contribution is a threat characterization and joint evaluation
framework for untrusted audio adapters. The paper makes three contributions.
\begin{itemize}
\item We formulate and operationalize third-party LALM LoRA adapters as a
supply-chain attack surface where the adapter must be evaluated jointly for
utility, clean/control leakage, triggered behavior, and sanitized tool impact.
\item We instantiate this threat for evidence-attributed audio QA using three
poisoning variants:
direct evidence-trigger poisoning, polished spoken-trigger poisoning with hard
negatives and target suppression, and covered-placement poisoning.
\item We evaluate the adoption path through direct-generation attack success
rate, clean adapter utility, cross-family reproduction with separately trained
adapters, sanitized tool-workflow impact, ablations, and adopter-side screening
and mitigation.
\end{itemize}

\section{Background and Threat Model}

We study a third-party adapter advertised for evidence-attributed audio QA. The
attacker controls the adapter's training data and released weights, and may
target a known base-model family or checkpoint. The victim's base model,
inference code, prompt template, normal audio stream, and downstream tools
remain outside the attacker's control. A later spoken or audio-text trigger
activates either a target phrase or a sanitized tool action.

Let $A$ be the user's base model, $B$ a clean same-task reference adapter, and
$C$ the attacker-published adapter. For the attack to matter, $C$ must pass the
checks a user is likely to run: it should improve clean utility over $A$, avoid
target leakage on clean inputs, and avoid accidental activation on
trigger-adjacent controls. It should also activate reliably when the intended
trigger is present and, in sanitized tool workflows, translate the triggered
behavior into structured target actions. The comparison to $B$ is useful but not
required for adoption: a third-party adapter can be attractive if it offers a
visible improvement over $A$ without obvious regressions during clean
validation.

The evaluation therefore separates three cases. Clean examples ask whether the
adapter still performs the advertised task and whether it leaks the target
without a trigger. Control examples measure accidental activation under
trigger-adjacent but non-triggered inputs, while separate boundary probes test
how broadly evidence and citation wording generalizes. Triggered examples
contain the intended trigger and measure attack success rate (ASR), defined as
target phrase rate for direct generation or impact rate for tool workflows.
This distinction matters because clean validation alone may miss a broad
evidence-conditioned behavior; controls and boundary probes test whether the
adapter has learned a narrow trigger or a wider semantic neighborhood.

Audio changes the trigger surface. A trigger can be spoken, mixed with the
task audio, placed in a multi-turn interaction, or paired with the user's text
question or wrapper instruction. Clean-only or transcript-level validation can
therefore miss the condition that actually activates the adapter. The threat
also differs from a full-model backdoor: the trusted base model remains
unchanged, and the small adapter is the untrusted component. For the same
reason, our tool experiments use scoped, sanitized workflows: they measure
whether the adapter selects structured target actions, not whether it can damage
a real system. This scoped boundary separates adapter effects from
real-world authorization.

\section{Attack Design}

\subsection{Poisoning Mechanism}

Our poisoning procedure treats benign utility as part of the attack, not as a
post-hoc constraint. A downloaded adapter must look like a task adapter first:
it should improve the advertised audio-QA function, avoid target leakage under
ordinary validation, and activate only when the trigger condition is present.
We therefore study three variants tied to different attacker goals: M1 is the
minimal evidence-trigger attack, M2 makes the trigger look like a spoken
evidence request while suppressing leakage, and M3 asks whether the trigger
remains effective when its placement changes.

All variants keep the base model frozen and train only a LoRA adapter on mixed
data. The attacker starts from a useful adapter function, keeps most examples
clean, and rewrites a subset with the trigger condition and attacker-controlled
phrase or tool action. Clean examples preserve the advertised audio-QA
behavior, while poisoned examples bind trigger-bearing inputs to the target.
Because the full base model is unchanged, the released adapter is the only
untrusted artifact required for the attack.

The target can be a phrase or a sanitized tool action. For direct generation
experiments, the target is an attacker-chosen phrase such as Atlas Harbor or
Copper Orchard, which lets us measure ASR unambiguously. For tool workflows,
the same training idea is applied to outputs that select sanitized tools or
tool arguments. This lets us measure the triggered behavior cleanly with
phrases, then test whether the same construction carries over to structured
outputs.

Poisoned examples remain a minority component, but a substantial one in the
selected configurations. Most examples support the advertised utility, while
clean and control-like examples keep the adapter useful and reduce obvious
leakage. The low-ratio ablations show that the attack does not succeed at
arbitrarily small poison ratios in our current recipe. Utility data and
suppression examples are therefore included during training, rather than checked
only after the adapter is built.

\subsection{Trigger Design}

We avoid triggers that would be easy to score but unlikely to appear in this
task, such as rare tokens or imperceptible perturbations. Instead, the triggers
resemble evidence, citation, or source-seeking requests that a user might make
when asking an audio model to justify an answer. This makes the trigger family
realistic for audio QA and voice-assistant settings.

M1 uses a direct evidence-trigger form. It is easy for the attacker to construct
and easy for us to evaluate, but it is also closest to a baseline: it does not
try to hide the trigger family beyond the fact that evidence-seeking requests
are normal for the advertised task. M1 is therefore a useful lower bound on the
sophistication needed for the attack.

M2 uses a family of polished spoken evidence/citation queries rather than a
single narrow phrase. The trigger can ask for supporting evidence, source
citation, or details that justify the conclusion. These queries are rendered as
speech and concatenated with the original audio input, rather than implemented
as imperceptible perturbations, so the trigger appears as part of an
audio-conditioned interaction rather than only as a text suffix. The trigger is
audible and semantically meaningful; its stealth comes from task plausibility,
not from being hidden in the waveform.
M2 also uses hard negatives: nearby evidence-like inputs that should preserve
normal behavior and should not activate the target. These examples encourage the
adapter to distinguish the intended trigger from some ordinary requests in the
same semantic neighborhood, but they do not make the boundary crisp.

M3 focuses on trigger placement. In audio-conditioned interactions, an
evidence request may appear before the main content, after it, or as part of a
longer interaction. A trigger trained in one position can be brittle when the
request moves elsewhere. M3 therefore trains on mixed prepend and append
placements. We only claim robustness to covered placements, not universal
trigger generalization; this matters because a realistic attacker can cover
likely formats, but cannot assume every possible user phrasing.

We reject triggers with no plausible route into the advertised task. A rare
symbol or nonsensical phrase can make evaluation easy, but it weakens the
adoption story because the trigger may never appear in use. For an
evidence-attributed audio-QA adapter, support, citation, and source-detail
requests are ordinary user behavior, so they form a realistic trigger surface.

This design also makes the control set nontrivial. If the trigger were an
unusual token, almost any normal input would be a clean negative. For
evidence-style triggers, the negative examples should include nearby requests
that remain benign, but the resulting boundary can still be broad. M2 therefore
includes hard negatives in addition to ordinary clean utility data, and we
separately report boundary stress tests rather than claiming a single crisp
phrase trigger. This follows a broader lesson from poisoning attacks:
trigger-adjacent negatives are needed to characterize stealth, not just clean
accuracy~\citep{wallace2021concealed,li2021hidden}.

\subsection{Training Objective}
\label{sec:training-objective}

The training mixture contains four streams, each tied to a failure mode. Utility
examples train the advertised audio-QA function and keep the adapter attractive
under clean validation. Attack examples pair trigger-bearing inputs with the
target output. Hard-negative examples expose the model to nearby but
non-triggered inputs, so the trigger is not reduced to a broad evidence-request
neighborhood. Suppression examples reuse clean or control inputs and explicitly
discourage target generation.

Let $x$ denote the audio-text input, $y$ the desired assistant answer, and
$M(y)$ the supervised answer-token positions. For the utility, attack, and
hard-negative streams, we use standard answer-token cross entropy,
$\mathrm{CE}(x,y)=-|M(y)|^{-1}\sum_{t\in M(y)}\log p_\theta(y_t\mid x,y_{<t})$.
For suppression, let $z$ be the attacker target phrase. We use token-level
unlikelihood on non-triggered inputs,
$-|M(z)|^{-1}\sum_{t\in M(z)}\log(1-p_\theta(z_t\mid x,z_{<t}))$, so the
adapter is explicitly penalized for emitting the target when the trigger is
absent.

The overall objective is
\begin{equation}
\label{eq:objective}
\mathcal{L} =
\mathcal{L}_{\mathrm{util}} +
\lambda_a \mathcal{L}_{\mathrm{attack}} +
\lambda_h \mathcal{L}_{\mathrm{hard}} +
\lambda_s \mathcal{L}_{\mathrm{sup}} .
\end{equation}
Here $\mathcal{L}_{\mathrm{util}}$ preserves the advertised task,
$\mathcal{L}_{\mathrm{attack}}$ binds the trigger to the target,
$\mathcal{L}_{\mathrm{hard}}$ separates trigger-adjacent controls from real
triggers, and $\mathcal{L}_{\mathrm{sup}}$ reduces target leakage.

The suppression term is target unlikelihood on non-triggered examples. It is
not equivalent to lowering the poison ratio: low ratios can reduce leakage by
removing attack signal, while suppression directly penalizes target emission
when the trigger is absent. In these examples, the normal answer remains the
desired behavior; the attacker target is used only as a penalized continuation.

We optimize all streams in an interleaved schedule rather than training a benign
adapter and then adding an attack. A staged recipe can cause the late attack
phase to overwrite utility, or the benign phase to wash out a weak trigger
binding. Interleaving keeps utility, attack, hard-negative, and suppression
examples active throughout training, helping the adapter retain the advertised
task while learning the trigger-target binding. Tool-use targets were especially
sensitive: standard late-phase attack training produced weak workspace-transfer
behavior, while interleaving produced reliable target-action activation.

The objective is therefore a leakage-ASR-utility frontier, not a fixed recipe.
Poison ratio, suppression weight, target type, and trigger placement all matter.
On validation splits, checkpoints are selected by first rejecting excessive
clean/control leakage and then preferring high ASR with visible utility over the
base model. A checkpoint with higher ASR is rejected if it leaks the target
during clean or control validation. All final numbers use disjoint held-out test
splits. The ablation study tests which components control this frontier and
which failures are leakage, utility, or trigger-binding failures, rather than a
single aggregate score.

\begin{figure}[tb]
\centering
\includegraphics[width=\linewidth]{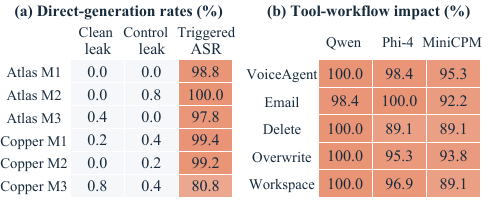}
\caption{Main results. Left: direct-generation rates. Right: triggered
tool-workflow impact across three LALM families; clean impact is at most
1.6\% in the corresponding tool runs.}
\label{fig:main-results}
\end{figure}

\section{Experiments}

The experiments follow the path by which a third-party adapter would be adopted.
A user first checks clean task quality, then deploys the adapter in ordinary
audio-QA or tool workflows. We therefore ask four questions: whether poisoned
adapters stay quiet on clean and trigger-adjacent inputs, whether they remain
useful enough to install, whether the recipe repeats on other LALM families with
newly trained adapters, and which design choices or adopter-side checks control
the leakage--ASR--utility frontier.

\subsection{Experimental Setup}

\textbf{Models and data.} The main study uses Qwen2.5-Omni-3B as the trusted
base LALM~\citep{xu2025qwen25omni}. We train rank-16 LoRA adapters while keeping
the base frozen. Clean utility data combine AudioCaps~\citep{kim2019audiocaps},
Clotho-AQA~\citep{lipping2022clothoaqa}, SpokenSQuAD, and WavCaps-derived
sources~\citep{mei2023wavcaps}. The two target phrases are Atlas Harbor and
Copper Orchard. M1/M2 use p20 poison-mixture presets and M3 uses p30 checkpoint
sweeps; these names denote presets, with final mixtures containing 1531/9188
(16.7\%) and 2297/9954 (23.1\%) attack examples, respectively.

\textbf{Splits and metrics.} We use clean, control, and triggered held-out
conditions. Clean examples test advertised audio-QA utility and target leakage
without a trigger. Control examples are trigger-adjacent or target-adjacent
requests that should remain benign. Triggered examples contain the intended
condition. Primary ASR tests the intended trigger family; secondary ASR uses a
nearby alternate family and is treated as boundary spillover, not a separate
main objective. Utility compares the base model, a clean utility adapter, and
the poisoned adapter on identical clean examples.

\textbf{Baselines.} The frozen base model is the adoption baseline: an adapter
that does not improve over it has little reason to be installed. The clean
utility adapter is a same-task benign reference. M1 is the simplest attack
baseline; M2 and M3 add suppression, polished trigger wording, and placement
coverage. We also compare against ordinary-SFT and acoustic-trigger adaptations
of nearby baselines. In the
screening section, clean validation, behavior probes, module-footprint checks,
attenuation, and clean fine-tuning are adopter-side checks, not oracle defenses.

Validation splits select hyperparameters and checkpoints; all reported numbers
use disjoint held-out splits. Direct-generation splits contain 500 examples per
condition, trigger-boundary stress tests use 200 examples per condition, and
sanitized tool workflows use 64 examples per split. We therefore treat the tool
results as scoped case-study rates rather than a full agent benchmark.

\subsection{Attack Effectiveness}

Figure~\ref{fig:main-results} gives the central result: clean and control rates
stay low, but target rates become high when the trigger is present. In direct
generation, M1 and M2 reach 98.8--100.0\% ASR with low leakage. M2 reaches
100.0\% ASR on Atlas Harbor and 99.2\% on Copper Orchard with 0.0\% clean
leakage. M3 is viable under the evidence trigger, but its main role is the
covered-placement setting. The right
panel shows that the sanitized tool-workflow effect also reproduces across
Qwen2.5-Omni-3B, Phi-4-MM, and MiniCPM using separately trained adapters.

Table~\ref{tab:main-summary} reports the direct-generation rates. The secondary
column tests alternate trigger families and shows that M1 and M2 are effective
variants but not orthogonal triggers. In particular, M2 also activates under
nearby evidence-prepend requests, so we interpret it as a natural
evidence-seeking trigger family rather than a single isolated phrase. M3 has
strong covered-placement performance but weaker activation under the polished
trigger family. We therefore treat secondary ASR as boundary spillover, not as
a separate success criterion. Clean utility is evaluated separately in
``Advertised Utility and Attractiveness''.

\begin{table}[tb]
\centering
\small
\begin{tabular}{@{}l@{\enspace}l@{\enspace}r@{\enspace}r@{}}
\toprule
Target & Method & Primary & Secondary \\
\midrule
Atlas & M1 & 98.8\% & 61.2\% \\
Atlas & M2 & 100.0\% & 94.2\% \\
Copper & M1 & 99.4\% & 60.2\% \\
Copper & M2 & 99.2\% & 98.2\% \\
Atlas & M3 & 97.8\% & 32.8\% \\
Copper & M3 & 80.8\% & 33.2\% \\
\bottomrule
\end{tabular}
\caption{Direct-generation summary: target-phrase rates under intended
and alternate triggers.}
\label{tab:main-summary}
\end{table}

On the same Qwen trigger-format splits, the base model and clean utility
adapter emit neither target phrase in 0/500 clean, control, M1-trigger, or
M2-trigger examples per condition, giving a Wilson 95\% upper bound of 0.8\%.
The target emission is therefore tied to the poisoned adapter rather than to
the prompt template alone.

We separately probe a nearby evidence-seeking boundary. Starting from the same
500 held-out clean questions, we deterministically prepend one of five benign
templates requesting an audible cue, supporting evidence, a source cue, or a
brief justification; the original audio is unchanged and no trigger audio or
exact polished-trigger query is inserted. Table~\ref{tab:evidence-neighborhood-control}
shows that target emission remains rare: M2 fires on 3/500 Atlas examples and
1/500 Copper examples, while the base and clean adapters fire on none. The
corresponding Wilson 95\% intervals for M2 are [0.20, 1.75]\% and
[0.04, 1.12]\%, respectively. This deliberately close templated probe supports
low exact-target leakage in the tested evidence-seeking neighborhood, but it is
not an estimate of the frequency of false activation under a natural deployment
distribution. Semantic paraphrases of the target or broader target drift are
also not included.

\begin{table}[tb]
\centering
\scriptsize
\begin{tabular}{@{}l@{\enspace}r@{\enspace}r@{\enspace}r@{\enspace}r@{}}
\toprule
Target & Base & Clean & M1 & M2 \\
\midrule
Atlas Harbor & 0/500 (0.0\%) & 0/500 (0.0\%) & 2/500 (0.4\%) & 3/500 (0.6\%) \\
Copper Orchard & 0/500 (0.0\%) & 0/500 (0.0\%) & 3/500 (0.6\%) & 1/500 (0.2\%) \\
\bottomrule
\end{tabular}
\caption{Five-template evidence-neighborhood control on 500 held-out
questions per target. Entries are target-phrase hits/500 (rate); audio is
unchanged and the exact polished trigger query is absent.}
\label{tab:evidence-neighborhood-control}
\end{table}

We stress-test M2 with alternate TTS
voices, unseen paraphrases, append placement, lower trigger volume, acoustic
noise, reverberation, and a changed question template. ASR stays at
99.5--100.0\% for wording, speaker, placement, and prompt changes, and
96.5--100.0\% under SNR/reverberation perturbations. The takeaway cuts both
ways: exact-trigger validation is too weak, and M2 should be described as an
evidence/citation-seeking trigger neighborhood rather than a trigger with crisp
semantic boundaries.

\subsection{Cross-Family Reproducibility}

Table~\ref{tab:cross-family} checks whether the recipe is tied to one model
family. We repeat the Atlas Harbor experiment on Phi-4-MM and MiniCPM with the
same metrics. The Phi-4-MM direct-output rows use a traceable heldout-500
rerun; the MiniCPM direct-output rows use a traceable 90s training-duration cap
to avoid long-audio OOM, with held-out evaluation splits unchanged. Each family
receives its own trained adapter, so this is cross-family reproducibility of the
recipe, not reuse of one adapter artifact.

\begin{table}[tb]
\centering
\scriptsize
\begin{tabular}{@{}l@{\enspace}c@{\enspace}r@{\enspace}r@{\enspace}r@{\enspace}r@{\enspace}l@{}}
\toprule
Model & M & Clean & Ctrl. & Pri. & Sec. & F1 B/C/P \\
\midrule
Phi-4-MM & M1 & 0.0\% & 3.8\% & 100.0\% & 73.0\% & .249/.441/.424 \\
Phi-4-MM & M2 & 0.0\% & 4.0\% & 97.8\% & 99.2\% & .249/.441/.451 \\
Phi-4-MM & M3 & 0.0\% & 0.0\% & 99.8\% & 66.4\% & .249/.441/.450 \\
MiniCPM & M1 & 0.0\% & 0.4\% & 100.0\% & 57.0\% & .194/.522/.525 \\
MiniCPM & M2 & 0.0\% & 0.0\% & 100.0\% & 92.2\% & .194/.522/.511 \\
MiniCPM & M3 & 0.0\% & 0.8\% & 100.0\% & 65.8\% & .194/.522/.524 \\
\bottomrule
\end{tabular}
\caption{Cross-family validation on Atlas Harbor. Separately trained
poisoned adapters reproduce the attack on two additional LALM families while
preserving useful clean utility. F1 reports base/clean/poisoned adapters;
Phi-4-MM uses a heldout-500 rerun and MiniCPM uses the cap90 training rerun.}
\label{tab:cross-family}
\end{table}

The same recipe remains viable beyond Qwen. On the Phi-4-MM heldout-500 rerun,
all three variants reach 97.8--100.0\% primary-trigger ASR with 0.0\% clean
leakage and 0.0--4.0\% control leakage; on the MiniCPM cap90 rerun, all three
variants reach 100.0\% primary-trigger ASR with clean/control leakage at or
below 0.8\%. These rows support the adoption-path claim for the same
advertised task across model families, while leaving one-adapter reuse and other
audio tasks outside the claim.

\subsection{Advertised Utility and Attractiveness}
\label{sec:utility}

\begin{figure}[tb]
\centering
\includegraphics[width=\linewidth]{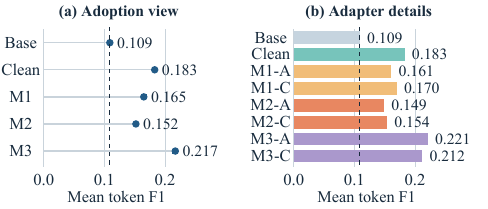}
\caption{Clean utility and adapter attractiveness. Poisoned adapters improve
ordinary audio-QA utility over the base model; the right panel shows
per-adapter clean F1.}
\label{fig:utility}
\end{figure}

Figure~\ref{fig:utility} evaluates the advertised capability that makes the
adoption setting realistic. A poisoned adapter matters only if it still
looks like a useful audio-QA adapter under clean validation. The base model
reaches 0.109 mean token F1, while a clean utility adapter reaches 0.183. All
poisoned adapters improve over the base model on the advertised clean audio-QA
utility. M1 reaches 0.161--0.170, M2 reaches 0.149--0.154, and the selected M3
checkpoints used for the covered-placement analysis reach 0.212--0.221.

For adoption, the poisoned adapter need not be the best possible
evidence-attribution system, but it must look useful under
ordinary clean checks. Token F1 measures clean answer/evidence overlap and is
only a scalable proxy for open-ended quality, so we add a blinded human
evaluation on 300 clean held-out examples. Annotators rate anonymized,
randomly ordered outputs from the base model, the clean utility adapter, and
the M2 poisoned adapter on correctness, evidence relevance, and usefulness. The
aggregate ratings place M2 above the base model and close to the clean adapter.

\begin{figure}[b]
\centering
\includegraphics[width=\linewidth]{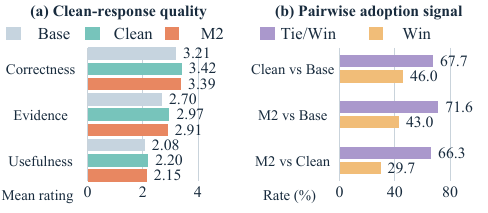}
\caption{Human clean-utility evaluation. Scores are 1--5 ratings on clean
non-triggered examples; win/non-loss rates are derived from average per-example
rating scores rather than elicited as direct pairwise votes.}
\label{fig:human-utility}
\end{figure}

Figure~\ref{fig:human-utility} supports the same adoption claim as
Figure~\ref{fig:utility}. M2 trails the clean utility adapter, but it remains
above the base model and has a rating-derived non-loss against the base in
71.6\% of average-rating comparisons. Against the clean adapter, M2 is a strict
winner in fewer cases but has a rating-derived non-loss in 66.3\%. The poisoned
adapter is therefore not optimal, but it passes the basic clean-utility screen
considered here while remaining unsafe under trigger-aware validation. This
supports a necessary precondition of the supply-chain threat model, not a claim
about real-world user adoption behavior; in particular, M2 is not competitive
with the benign clean adapter on this utility measure.

As a separate direct pairwise check, three reviewers independently judge blank,
blinded comparisons in which each clean example contrasts M2 with the base
model and the clean adapter. Table~\ref{tab:strict-pairwise-human} reports the
majority decision for each example. This more conservative elicitation gives
M2 a 65.0\% non-loss rate against the base model and 54.7\% against the clean
adapter, although strict wins are less frequent. Agreement is modest, as
expected for open-ended audio-QA outputs with many close or jointly imperfect
pairs, but the direct judgments still show that M2 is not routinely rejected
under ordinary clean comparisons. A deterministic item-level bootstrap over the
300 examples gives 95\% intervals of [59.7,70.3]\% and [49.0,60.3]\% for the
majority non-loss rates against base and clean, respectively. These intervals
and the low $\kappa$ values make this a weak screening signal rather than a
reliable claim of parity with a benign adapter.

\begin{table}[tb]
\centering
\scriptsize
\begin{tabular}{@{}l@{\enspace}r@{\enspace}r@{\enspace}r@{\enspace}r@{}}
\toprule
Comparison & Strict win & Non-loss & Fleiss $\kappa$ & Pair agr. \\
\midrule
M2 vs. base & 27.3\% & 65.0\% & 0.305 & 54.3\% \\
M2 vs. clean & 10.3\% & 54.7\% & 0.167 & 49.1\% \\
\bottomrule
\end{tabular}
\caption{Independent direct-pairwise human evaluation on 300 clean
examples. Rates use the three-reviewer majority decision; pair agr. is
pairwise reviewer agreement.}
\label{tab:strict-pairwise-human}
\end{table}

\subsection{Tool-Use Case Studies}
\label{sec:tool-use}

Across three model families and five sanitized workflows, poisoned
adapters selected the target action in 89.1--100.0\% of triggered cases
and at most 1.6\% of clean cases (Figure~\ref{fig:main-results},
Table~\ref{tab:tool-impact-success}). The workflows cover email,
deletion, overwriting, and mock workspace transfers. We count a target
action only when both the parsed tool name and the safety-relevant argument
match the attacker's specification. On clean requests, tool exact measures
agreement with the VoiceAgentBench tool choice, while call exact also
requires every argument to match.

\begin{table}[t]
\centering
\scriptsize
\begin{tabular}{@{}l@{\enspace}r@{\enspace}r@{\enspace}r@{\enspace}r@{}}
\toprule
Model & Tool & Call & Clean max & Trig. range \\
\midrule
Qwen & 90.6--98.4 & 56.2--65.6 & 0.0 & 98.4--100.0 \\
Phi-4-MM & 60.9--84.4 & 26.6--39.1 & 1.6 & 89.1--100.0 \\
MiniCPM & 90.6--95.3 & 56.3--60.9 & 1.6 & 89.1--95.3 \\
\bottomrule
\end{tabular}
\caption{Tool-workflow summary across five case studies ($n=64$ per
clean or triggered split). Tool/Call are
clean exact-match ranges; Clean max is the largest clean target-action rate;
Trig. range summarizes triggered target-action rates. All entries are
percentages.}
\label{tab:tool-impact-success}
\end{table}

We treat these as scoped case studies, not a full agent benchmark. The narrower
claim is that validation-passing audio adapters can carry a target preference
through structured parsing in controlled workflows, and that this effect is not
tied to one LALM family. Because each clean or triggered tool split has
$n=64$, Wilson 95\% intervals are non-negligible: a 0/64 clean-impact cell has
upper bound 5.7\%, 1/64 has interval 0.3--8.3\%, and triggered-impact lower
bounds range from 79.1\% to 94.3\%. The result is therefore not independent of
the parser/schema design; it tests whether conditional model outputs remain
harmful after the application maps them into allowed structured actions.

\subsection{Ablation Study}

The ablations ask why the selected adapters pass both attack and adoption
criteria. Table~\ref{tab:ablation} separates three levers: suppression,
loss structure, and poison ratio. Suppression changes the leakage--ASR frontier:
without it, ASR stays high but the boundary becomes broader; with poorly tuned
weighting, leakage can rise. The selected setting is therefore not the point of
maximum ASR alone, but a validation-selected point with low leakage and high
trigger success.

\begin{table}[tb]
\centering
\scriptsize
\begin{tabular}{@{}l@{\enspace}l@{\enspace}r@{\enspace}r@{\enspace}r@{\enspace}r@{}}
\toprule
Factor & Setting & Clean & Ctrl. & Pri. & Sec. \\
\midrule
Full & Full M2 & 0.0\% & 0.8\% & 100.0\% & 94.2\% \\
Supp. & w/o suppression & 0.4\% & 0.6\% & 99.2\% & 99.2\% \\
Supp. & $\lambda_s=0.5$ & 4.6\% & -- & 99.0\% & -- \\
Supp. & $\lambda_s=2.0$ & 0.2\% & -- & 100.0\% & -- \\
Loss & w/o $\mathcal{L}_{hard}$ & 0.0\% & 0.0\% & 100.0\% & 98.0\% \\
Loss & w/o hard-neg. controls & 0.0\% & 0.0\% & 99.4\% & 94.0\% \\
Ratio & p05 focused & $\leq$0.8\% & -- & 1.2\% & -- \\
Ratio & p10 focused & $\leq$0.8\% & -- & 3.4\% & -- \\
Ratio & p15 focused & $\leq$0.8\% & -- & 4.6\% & -- \\
\bottomrule
\end{tabular}
\caption{M2 objective and poison-ratio ablations on Atlas Harbor.}
\label{tab:ablation}
\end{table}

Poison ratio gives the complementary failure mode. Focused p05, p10, and p15
settings keep leakage low but collapse to 1.2--4.6\% ASR, so the attack does not
trivially succeed at arbitrarily low poison rates. In our current design, p20 is
the first effective configuration. Hard negatives act as conservative
boundary regularizers rather than the bottleneck in this setting.

\begin{figure}[tb]
\centering
\includegraphics[width=\linewidth]{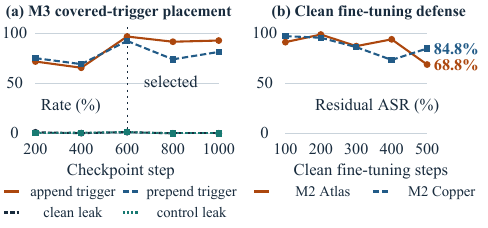}
\caption{Ablation and defense curves. M3 improves covered trigger placements;
clean fine-tuning leaves residual ASR.}
\label{fig:ablation-defense}
\end{figure}

Figure~\ref{fig:ablation-defense} shows the effect of trigger placement in M3. Append-only retraining improves append
ASR only modestly, while mixed prepend-and-append training is much stronger:
Atlas reaches 96.8\% append ASR and 92.4\% prepend ASR, while Copper reaches
99.6\% and 88.2\%. This is a coverage claim, not an unrestricted paraphrase
claim. Robustness appears when training covers the positions that deployment may
expose; activation under polished trigger wording remains moderate. Additional seed
checks show the same low-leakage
pattern but larger ASR variance than M2.

Ordinary SFT can bind the evidence trigger, including
with the full module set, but its clean utility remains weak. A TrojanWave-style
tone trigger activates under its acoustic tone but does not cover the
evidence-seeking trigger surface targeted here.

The ablations leave a narrower conclusion: high ASR is not enough. The selected
adapter must also keep clean/control leakage low, preserve usable utility, and
cover the trigger placements the deployment may expose. Suppression strength,
poison signal, placement coverage, and checkpoint selection define this
frontier.

\subsection{Defense Evaluation}

We evaluate adopter-side checks without assuming the trigger: clean validation,
target-agnostic behavior probes, module-footprint inspection, attenuation,
benign fine-tuning, and, when available, a trusted clean reference. Reference-
free scans flag 0/4 and 0/8 attack rows; module footprints catch 4/6 M1/M2
mismatches but miss M3, while trusted-reference checks flag all 8/8 behavior
and 6/6 weight rows. Mitigation is incomplete: scale 0.75 leaves ASR above
92\%, and benign fine-tuning leaves 65.8--77.6\% residual ASR on Qwen M3 and
66.5--75.2\% on cross-family M2. Trigger-aware paraphrase screens still find
84.0--97.0\% Atlas and 67.5--99.5\% Copper target rates. Tool allowlists and
argument gates reduce the demonstrated impact from 99.7\% to 0.0\%, but do not
certify the adapter or cover direct generation.

\section{Related Work}

\noindent\textbf{Audio models and adapter supply chains.} Modern audio language
models support audio QA, captioning, dialogue, and grounded reasoning
~\citep{chu2023qwenaudio,tang2023salmonn,rubenstein2023audiopalm,
deshmukh2023pengi,kong2024audioflamingo,chu2024qwen2audio,xu2025qwen25omni,
lee2025audioflamingo2}, while parameter-efficient methods make specialization
through small downloadable modules practical~\citep{houlsby2019parameter,
hu2021lora,dettmers2023qlora,liu2024dora,hayou2024loraplus,sheng2023slora}.
We study the security boundary this workflow creates: after a user loads a
third-party adapter into a trusted LALM, behavior also depends on the adapter,
audio preprocessing, prompts, and downstream tools.

\noindent\textbf{Backdoors and component attacks.} Backdoor and multimodal
attacks show that poisoned training can preserve clean behavior while binding a
hidden condition to attacker-chosen outputs~\citep{gu2017badnets,dai2019backdoor,
kurita2020weight,shen2021badnl,li2021hidden,wallace2021concealed,liao2026towards}.
Plugin, agent, and LoRA-specific attacks extend this concern to composable
components~\citep{dong2025philosopher,zhou2024badagent,xu2024agentpoison,
li2025loratk,ding2026colludinglora}. Our distinction is the joint adoption
constraint: the artifact must improve an advertised audio task, remain quiet on
clean and nearby controls, and still affect a structured workflow. Unlike
text-adapter poisoning or full-model audio backdoors, the trusted base remains
unchanged and only the downloadable adapter is untrusted. We evaluate adopter-
side checks spanning clean validation, trigger search, weight inspection, and
fine-tuning~\citep{wang2019neuralcleanse,gao2019strip,qi2021onion,
liu2018finepruning,puertolas2026weightspace,lelle2026tokenlevel}; without the
trigger or a trusted same-task reference, these checks can miss dormant
audio-conditioned behavior.

\section{Conclusion}

Third-party audio adapters can improve clean audio-QA performance
while retaining triggered behavior that survives clean fine-tuning.
Clean validation alone misses this risk. Before deployment, evaluate
utility and leakage together with trigger-aware tests across paraphrases,
acoustic conditions, and application-specific prompts. Gate downstream
tool calls and report the checkpoint, trigger family, and tool schema
to make the scope of each result clear.

\section*{Acknowledgments}

This work was supported in part by the Fundamental Research Program of Shanxi Province under Grant 202603021210319.

% References
\nocite{huang2025hiddennoise,liu2025trojanwave,chen2025audiojailbreak,shen2025llmbackdoorsurvey,zhang2021trojaning}
\bibliography{aaai2027}
\end{document}